\documentclass[aps, prl, twocolumn, oneside, 10pt, amsfonts, amsmath, nofootinbib, floatfix, superscriptaddress]{revtex4-2}
\usepackage{graphicx}
\usepackage[colorlinks=true, citecolor = red]{hyperref}
\usepackage{physics}
\usepackage{hhline}
\usepackage{caption}
\usepackage{subcaption}
\usepackage{blkarray}
\usepackage{enumitem}
\usepackage{cleveref}
\usepackage{xcolor}
\usepackage{wasysym}

\usepackage{multirow}
\usepackage{titlesec}
\usepackage{amsmath}

\begin{document}
\title{Ground state determination of quasiperiodic artificial spin ices}
\author{Ellie Weightman}
\author{Sam Coates}
\affiliation{Surface Science Research Centre and Department of Physics,\\
	University of Liverpool, Liverpool, L69 3BX, UK}

\begin{abstract}
Artificial spin ices are set by design, and their ground state is the reference against which annealed arrays and excitations are judged. On quasiperiodic tilings, however, finding such a ground state is a challenge. We exploit a local parity condition: every vertex of a planar island network can sit in its ground state if and only if each tile can be made to hold an even number of head-to-head or tail-to-tail corners. As a constraint, this turns the ground-state search into an integer optimisation, here solved to proven optimality for thirteen tilings including the Penrose family and hat tiling.
\end{abstract}
	\maketitle
	
Frustration arises whenever competing interactions cannot all be satisfied at once. In spin glasses it stems from disorder; in water ice and the pyrochlore spin ices it follows from the geometry of an ordered lattice, leaving a macroscopically degenerate ground state with finite entropy at zero temperature \cite{Pauling1935,Ramirez1999}. Artificial spin ices (ASIs) -- arrays of interacting, single-domain nanomagnets -- allow frustration to be set by design rather than discovered through material synthesis \cite{Nisoli2013}. Each island acts as an Ising macrospin, pointing either into or out of each vertex it joins. At the four-island vertices of square ASI, the lowest-energy states obey the ice rule -- two in, two out -- and the lowest of all alternates in and out around the vertex \cite{Wang2006,Morgan2013}; at the three-island vertices of kagome ASI, the lowest-energy states have two in and one out, or vice versa \cite{Qi2008}. More generally, the islands at a vertex favour alternating in and out, which is only possible when their number is even. In many geometries, however, these local preferences cannot all be met at once. This vertex frustration can force a fraction of vertices out of their ground states, and the freedom in where these excitations sit can lead to extensive degeneracy and emergent reduced dimensionality \cite{Morrison2013,Chern2013,Gilbert2016}.

Quasiperiodic or aperiodic tilings -- coverings of the plane that are long-range ordered, yet lack translational symmetry -- offer a near endless amount of design flexibility for such systems. Their vertices span a range and distribution of coordination numbers and unequal angles inaccessible in periodic lattices, and ASIs have now been built on, or simulated for, the Penrose \cite{Shi2018}, Ammann--Beenker \cite{Weightman2026}, hexagonal \cite{Weightman2027}, and hat \cite{Wang2026} tilings. In several, a fraction of vertices cannot reach their ground states in any configuration \cite{Shi2018,Weightman2026,Wang2026}. Crucially, however, the ground states of these systems rest on Monte Carlo simulations, proposed analytical constructions, or machine learning \cite{Shi2018,Weightman2026,Weightman2027,Wang2026,Kwon2022, Shi2025}, and none has been proven explicitly. More broadly, can one determine, for an arbitrary tiling, whether intrinsic excitations must occur, how many, and where? Finding the ground state of a tiling ASI \emph{a priori} -- before it is fabricated or simulated -- would provide a ground truth against which both experiment and simulation can be compared. We show that this is decided locally and governed by two simple conditions.

\begin{figure*}
	\centering
	\includegraphics[width=\linewidth]{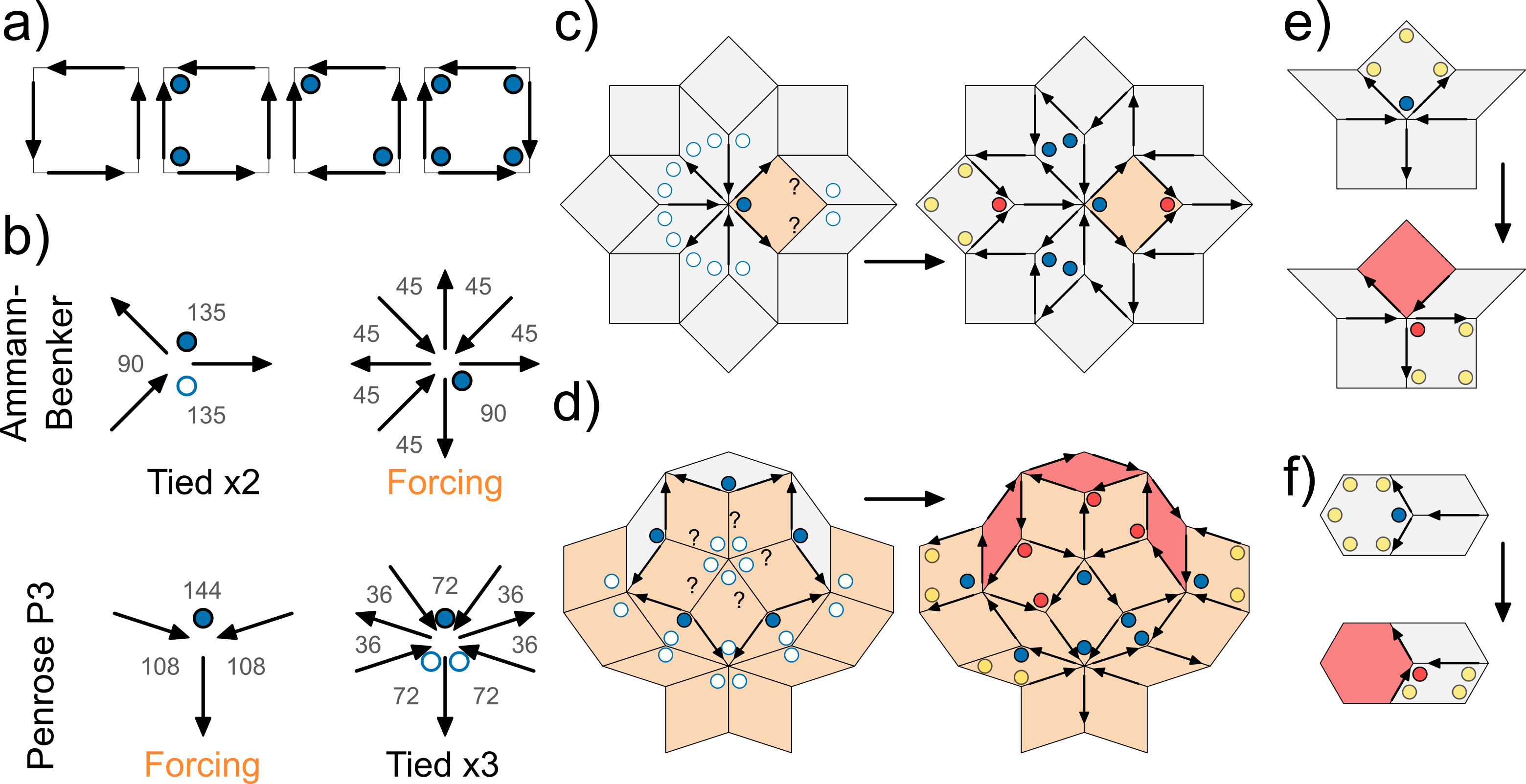}
	\caption{\textbf{(a)} A valid arrangement of magnetic moments on a tile will always have an even number of `reversals', indicated by the blue circles, which we call tokens. \textbf{(b)} Two different types of odd $z$ vertex, defined by their angular distribution. A vertex is tied if it can place a token at a non-unique widest angular separation, white token, or is forcing if only one such angle exists. \textbf{(c)} A forcing vertex (left) creates intrinsic excitations (right) as the orange square must `create' a token to recover even parity. Red tokens indicated an excitation, yellow where at least one token must be placed to recover even parity. \textbf{(d)} Neighbouring tiles that are connected by tied vertices form clusters, where a frustrated cluster cannot make every tile even without excitations (left). Tokens are placed (right), where the forcing vertices have their tokens moved to create excitations. \textbf{(e)} A vertex can be tied geometrically, but the tie can be made weakly forcing when an energetic model is attached (top). If the surrounding geometry requires it, an excitation moves this forced token placement (bottom). \textbf{(f)} Similar situation to \textbf{(e)}, where a stronger forcing tie-break is excited. \label{fig:tokens}}
\end{figure*}

First, consider walking around any tile. Each island moment points either with or against the direction of travel, switching only at corners where both islands point in or both point out -- a reversal. Since the walk returns to the island it started from, every tile must hold an even number of reversals; a square tile can hold zero, two, or four reversals, as indicated on \Cref{fig:tokens}(a), where blue circles indicate the sites of reversal up to symmetry. Second, we ask that each `vertex' within the ASI -- where nanoislands are at their closest approach -- sits in their lowest-energy state. The question is then whether every vertex can sit in its low energy state while delivering an even number of reversals to every tile across the tiling -- if they would leave a tile odd, no arrangement of moments can realise them, and a vertex on that tile must be excited. This is the frustrated-plaquette condition of Vannimenus and Toulouse \cite{Vannimenus1977}, and the minimal-loop criterion for vertex frustration in ASI \cite{Morrison2013}. We extend this criterion to the degenerate vertices that quasiperiodic tilings can host in abundance, for which frustration becomes a property of clusters of tiles rather than of single tiles. As tile parity holds on any planar tiling, this approach applies to any tiling ASI; here, we demonstrate it on thirteen, obtaining ground states proven optimal within a vertex model on finite patches of each. For tilings with finite local complexity, which tiles are frustrated is decided by finitely many collared tiles, and so holds across the infinite tiling.

\paragraph*{Model.}
We place one island at the midpoint of each tile edge, magnetised along it, such that the vertices of the ASI are those of the tiling, and the coordination $z$ of a vertex is its number of edges. Where a tile edge is a multiple of the unit length, we split it into unit edges, each with its own island, so that an edge of length two or three carries two or three islands. We model finite patches of our tilings, as ASIs are necessarily finite, although we discuss the infinite cases later on. Each vertex is assigned an energy for each of its states, here we have used energies calculated using mumax3 \cite{Vansteenkiste2014}, although all that is required is a consistent energetic scale across each vertex type and its levels. For even $z$, the lowest energy vertex state is simply a set of alternating in-out moments. For odd $z$, the ground state will exhibit a single reversal of spins. This is necessarily across the widest angular gap of a vertex, where the like ends of the two islands are furthest apart. It is convenient to treat this reversal as a \textit{token} that the vertex places in the tile containing that gap -- a tile is then even exactly when it holds an even number of tokens. In turn this determines two types of odd-$z$ vertex: a \textit{forcing} type -- an odd vertex with a unique widest gap which can place its token in a fixed or pre-determined tile, and a \textit{tied} type, with several equally wide gaps, which can potentially place it in any of them. \Cref{fig:tokens}(b) shows examples of forced and tied $z = 3$ and $7$ vertices from the Ammann-Beenker and Penrose P3 tilings, with arrows indicating the moments of their ground states. Blue circles indicate the placement of a token, white circles the location of the remaining tied token sites, and the number represents how many tied states there are. 

\paragraph*{Stuck tiles, clusters, and tie-breaks.}
Using this notation, we describe the three ways in which geometry-driven intrinsic excitations can arise. First: if a tile receives an odd number of forced tokens, but also contains a tied token site, then placing a token at this site will make the tile even. Conversely, a tile receiving an odd number of forced tokens with no available tied token at its remaining corners is stuck. Placing another token inside this tile makes it even, but requires a an excitation at one of its vertices. \Cref{fig:tokens}(c) demonstrates for the $z=7$ vertex in the Ammann-Beenker tiling, where on the left-hand side the relevant tiles have tokens placed based on the $z=7$ ground state. The forcing token sits inside a square tile which does not contain any tied tokens -- placing spins to create an even parity square and to also satisfy the remaining three vertices is impossible. On the right-hand side we place a red token in the square to indicate an excitation on the $z=3$ vertex, before propagating spin states and hence tokens to the surrounding tiles. This causes a further excitation on the opposing square tile, where yellow tokens indicate the potential sites which a token must be placed to even up the remaining square.

Second: two tiles are linked when a tied odd-$z$ vertex could place its token in either. Tiles joined through chains of such links form a cluster, where a closed cluster hosts intrinsic excitations whenever no placement of its tied tokens leaves every tile even. \Cref{fig:tokens}(d) shows an example of a frustrated cluster of tiles, coloured orange, on the Penrose P3 tiling surrounding a star vertex -- five $72^{\circ}$ rhombs meeting at their acute corners -- while the three grey tiles each hold an odd number of forced tokens and are not part of the cluster. No placement of tokens can let the star vertex sit in its ground state and leave every rhomb around the vertex even. In this instance, however, the star vertex and the $z=7$ vertex linked by a rhomb can both place their tied tokens inside it, which leaves its parity even and both vertices in their ground states. The remaining rhombs around the star are then evened up: four vertices are excited, each caused by a forced token being shifted across an edge shared by two neighbouring rhombs. In this case the original forcing tokens from the $36^{\circ}$ rhombs have been moved to illicit excitations, where we have recoloured these tiles red. 

Third, a tied vertex can become forcing once an energetic model is attached to the geometry. Consider the $z=5$ vertex of the Ammann--Beenker tiling in \Cref{fig:tokens}(e), which contains three $90^{\circ}$ angles. Geometrically, the choice of widest angle is a three-way tie, and any of the three squares can accept the token. The lowest-energy state, however, places the token in the square between the two $45^{\circ}$ rhombs (\Cref{fig:tokens}(e), top), and the vertex hence becomes somewhat forcing. As with our first case, if the square that receives the token cannot be made even by zero-cost placements at its other corners, an excitation must occur. Here, the excitation is a low-cost reassignment of the token to one of the other two squares (\Cref{fig:tokens}(e), bottom). Similarly, if every angle around an odd-$z$ vertex is equal, its token can be placed in any of the tiles that meet there. This tie can be broken by the surrounding tiles, as discussed, by the energetics of the vertex, or by both. \Cref{fig:tokens}(f) shows a $z=3$ vertex from the $H_{00}$ tiling, where the token has been placed according to the energetic model. This model accounts for the different edge lengths of the tiles, which strongly favour one placement. Once again, if the small hexagon that receives the token cannot be made even, an excitation occurs. In both cases, the reassigned token still sits in a widest angle, such that no geometric rule is broken: the geometry alone is not frustrated, and frustration appears only once the energetics select a preferred angle. The cost of such an excitation is therefore set by the energy splitting of the tie, rather than by a violation of the vertex rule.

Finally, we note that a rare fourth type of excitation can occur (observed only in the $H_{\frac{1}{2}\frac{1}{2}}$). These are created by a pinning of nearby clusters, whose excitations induce a local arrangement of moments. This can `trap' vertices in a higher energy level, despite them not breaking any geometric rule or energetic tie.

\begin{table*}[!tb]
	\caption{\label{tab:tilings} Each tiling evaluated under our model: $\rho_\mathrm{f}$ is the number of frustrated units per vertex, and $\rho_\mathrm{ex}$ is the number of excited vertices per vertex. All ground states are proven optimal within the vertex model, to a gap less than the difference between the two lowest energy levels of the vertices of each tiling. $\lambda = 1+\sqrt{2}$, $\varphi = \dfrac{1+\sqrt{5}}{2}$.}
	\begin{ruledtabular}
		\begin{tabular}{llcc}
		
			Tiling & Origin of excitation & $\rho_\mathrm{f}$  & $\rho_\mathrm{ex}$  \\
			\hline
			Ammann--Beenker \cite{Ammann1992, Weightman2026} & Cluster, energetic tie split, stuck tile & 2$\lambda^{-5}$ & $\lambda^{-2}-\lambda^{-4}+\lambda^{-5}$ \\
			Armchair \cite{TilingsEncyclopedia} & Cluster, stuck tile & $\dfrac{3}{20}$ & $\dfrac{3}{40}$ \\
			Bronze-mean hexagonal \cite{Dotera2017} & None &n/a & n/a\\[1ex]
			Hat   \cite{Smith2024, Wang2026}         & Stuck tile & $\dfrac{1}{1 + \varphi^4}$ & $\dfrac{1}{1 + \varphi^4}$\\[1.5ex]
			
			H$_{00}$  \cite{Coates2024}          & Energetic tie split  & n/a & $\dfrac{148\varphi-239}{4}$ \\[1.5ex]
		
			H$_{\frac{1}{2}\frac{1}{2}}$ (single-edge variant)  \cite{Coates2025, Weightman2027}          & Cluster  & $\dfrac{363 - 224 \varphi}{12}$ & $\dfrac{1023 - 632 \varphi}{12}$ \\[1.5ex]
			
			Octagonal $m,n = (1,1)$  \cite{Sayawen2026}          & Cluster &$\dfrac{1311-543\lambda}{7}$ & $\dfrac{1311-543\lambda}{14}$ \\
			Penrose P1 \cite{Penrose1974, Penrose1979, Shi2025}     & None & n/a & n/a \\
			Penrose P2 \cite{Gardner1977, Penrose1979}      & Cluster & $2\varphi^{-6}$ & $\dfrac{\varphi^{-2} -\varphi^{-10}}{\sqrt{5}}$ \\
			Penrose P3 \cite{Gardner1977, Penrose1979, Shi2018, Kwon2022}      & Cluster, stuck tile & $\dfrac{64\varphi - 102}{5}$ & $2\varphi-3$ \\			
			Rhombille    \cite{Coates2025, Matsubara2025}    & Energetic tie split & n/a & $\dfrac{62\varphi-99}{6}$ \\[1.5ex]
			Semi-detached house  \cite{Frettloh2002,TilingsEncyclopedia}   & Cluster, stuck tile & $\dfrac{3}{28}$ & $\dfrac{3}{56}$\\
			Stampfli 6-fold \cite{TilingsEncyclopedia}       & None & n/a & n/a \\

		\end{tabular}
	\end{ruledtabular}
\end{table*}

\paragraph*{Energetics.}
Which vertex pays the energetic cost per frustrated tile or cluster is set by the physical model under consideration. Here we are only concerned with a local model, such that the energy of the system is defined purely by the islands meeting at a vertex -- there are no pair-wise interactions between islands at adjacent vertices. We note that, for example, longer-range dipolar coupling will not remove the geometric frustration -- but it can shift the number of excitations, which vertices host the excitations, and how ties are resolved. Such coupling can also be described within the same integer program we use, as the product of two binary island directions can be linearised exactly \cite{McCormick1976}. 

\paragraph*{Locality.}
The preferred token placement at odd-$z$ vertices fix whether two islands' moments agree or disagree in direction around that tile. These constraints form a signed graph, which by Harary's balance theorem admits a consistent arrangement of moments if and only if every closed loop is balanced -- that is, if following the constraints around the loop returns each moment to itself \cite{Harary1953}. Every closed loop of moments across a tiling is built from loops both around the tiles and the vertices such a loop encloses. Now, a loop around a valid vertex is always balanced as each vertex takes a genuine physical state, and a loop around a tile is balanced exactly when the tile holds an even number of tokens. In other words -- and crucially -- the tokens in a tile are set by its corner vertex state, and these states are in turn set by the even parity tiles surrounding it. So, whether a tile can be made even requires only the collared tile -- the tile together with every tile it touches \cite{Anderson1998}. A tiling with finite local complexity has finitely many collared tiles, so a finite check across a suitably large patch is valid across the whole, infinite tiling. For tilings with finite local complexity generated by a primitive substitution, a ground state can further be distilled into decorated supertiles: as a supertile of sufficiently high order contains every collared tile, its decoration extends by substitution across the infinite tiling, providing an analytical description of the ground state.

\paragraph*{Ground states.}
To test these predictions, we compute the ground state of each tiling exactly. Recasting the vertex model as an integer linear program -- in which each vertex picks one state and each tile holds an even number of tokens -- allows a solver to return both the lowest-energy configuration and a lower bound on its energy, and so proves a configuration optimal once the two coincide. The ground state is then the solution of the integer optimisation
\begin{subequations}\label{eq:ilp}
	\begin{align}
		\text{minimise}\quad   & \sum_{v,k} E_{vk}\,x_{vk}, \label{eq:ilp-E}\\
		\text{subject to}\quad & \sum_{k} x_{vk} = 1 \quad \text{for each } v, \label{eq:ilp-v}\\
		& \sum_{(v,k)\in S_f} x_{vk} = 2 n_f \quad \text{for each } f, \label{eq:ilp-f}
	\end{align}
\end{subequations}
\noindent where $x_{vk} \in \{0,1\}$ equals one if vertex $v$ takes state $k$, $n_f$ is a non-negative integer, and $S_f$ is the set of vertex states that place a token in tile $f$. Here, \cref{eq:ilp-v} requires each vertex to take exactly one state, and \cref{eq:ilp-f} requires each tile to hold an even number of tokens. We solve this optimisation with the open-source solver HiGHS \cite{Huangfu2018}, through SciPy \cite{Virtanen2020}, which returns each configuration together with a lower bound on the energy that proves it optimal. Each state we have explored has been proven optimal to an energy gap less than the difference between the two lowest vertex energy states of each tiling. 

Table~\ref{tab:tilings} summarises our findings where we list the origin of excitation as according to our definitions above, the density of frustrated units (number of cluster tiles + stuck tiles), and the density of excitations. We report exact densities, which follow from the frequencies of local patches or isolated vertices, fixed by the self-similarity of each tiling \cite{Baake2013}. Densities and excitation structure agree on the previously stated ground states of the Ammann-Beenker, hat, and the P1/P3 Penrose tilings \cite{Weightman2026,Wang2026,Kwon2022,Shi2018, Shi2025}, and we refine the ground state of $H_{\frac{1}{2}\frac{1}{2}}$ \cite{Weightman2027}. The remaining tilings are evaluated without previous study. Patches of the ground states which exhibit intrinsic excitations are shown in \Cref{fig:states}.

\paragraph*{Degeneracy}  The degeneracy of these ground states originates largely from tied vertices whose geometric ties survive the application of the energetic model. Here, a token can move between equally favoured tiles, flipping the islands between tied vertices, at no cost in energy. Even vertices hold no token, and thus contribute no such freedom. As an example, the hexagonal Stampfli tiling retains mirror-symmetric ties across both $z=5$ vertices even after applying our energetic model. Both $z=5$ vertices have two square tiles, hence giving an entropy of $\ln 2$ per square across the tiling. Where the energetics break a tie, as at the $z=5$ vertex of the Ammann--Beenker tiling, the competing placements are instead only nearly degenerate. Excitations can then add further degeneracy when equivalent states offer equal-cost arrangements \cite{Weightman2026}.

\paragraph*{Outlook.}
The proven ground states provide a benchmark against which demagnetised and thermally annealed arrays can be compared directly. More broadly, the tile-parity check turns frustration into a design parameter. The choice of tiling, decoration, and island geometry sets which tiles are frustrated, where excitations sit, and, through tied vertices, how degenerate the ground state is. Such control is directly relevant to proposals for computation and magnonics in ASI \cite{Skjaervo2020,Gartside2022}. Finally, the argument requires only Ising-like units with local preferences on a planar network, and so should apply equally to any system that can be described as such, including colloidal \cite{Ortiz2016} and superconducting-qubit \cite{King2021} ices.

\paragraph*{Acknowledgements} SC acknowledges that this work was supported by EPSRC grant EP/X011984/1.
\bibliographystyle{unsrt}
\bibliography{ref}
\clearpage
\appendix
\onecolumngrid
\renewcommand\thefigure{A\arabic{figure}}    
  
\section{Densities in the infinite tilings}
\setcounter{figure}{0}  
\begin{figure*}[h]
	\centering
	\includegraphics[width=\linewidth]{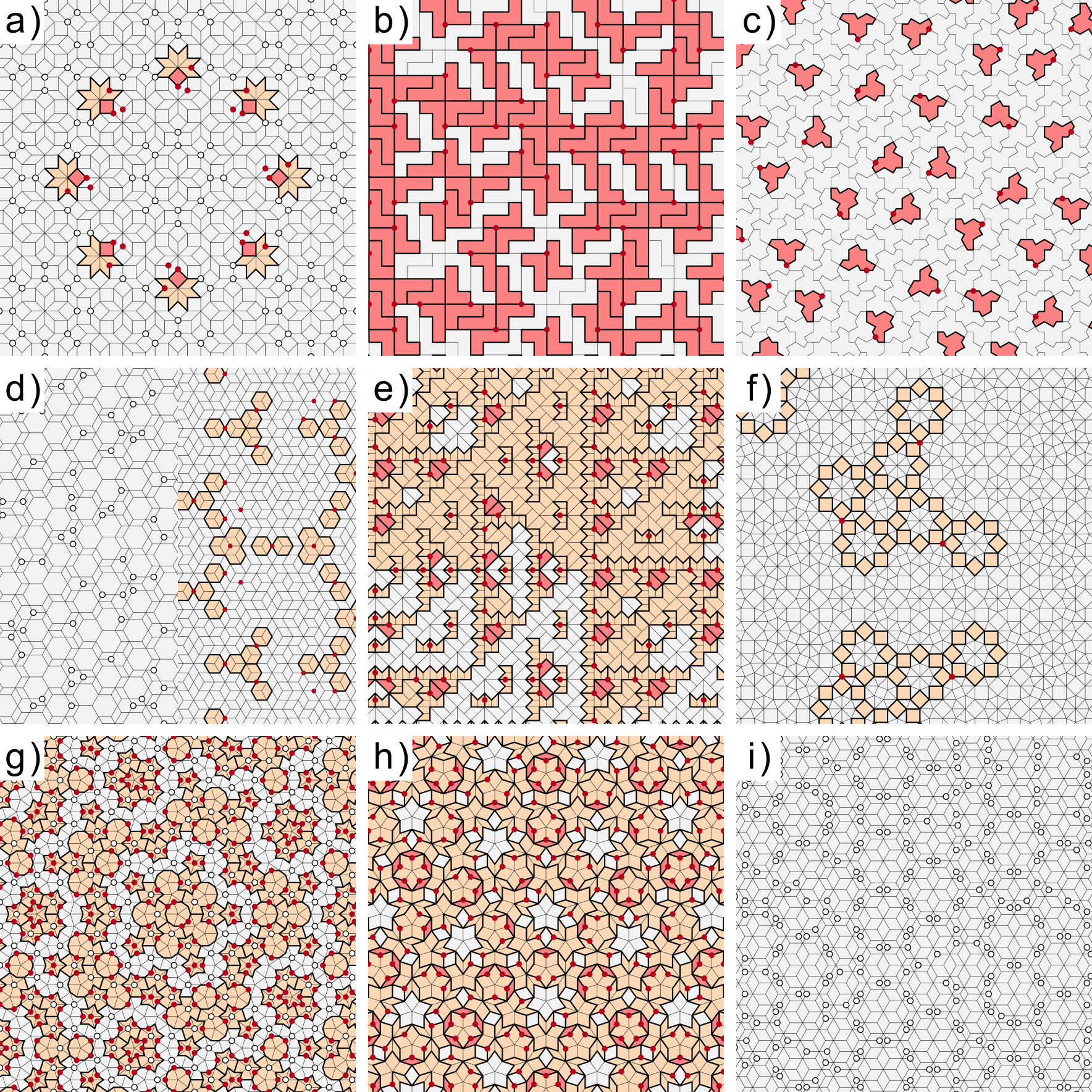}
	\caption{Patches of the ground states of tilings in \Cref{tab:tilings}. \textbf{(a--i)}: Ammann-Beenker, Armchair, Hat, $H_{00}$ (left) and H$_{\frac{1}{2}\frac{1}{2}}$ (right), semi-detached house, Octagonal $m,n = (1,1)$, Penrose P2, Penrose P3, Rhombille. Orange tiles are frustrated clusters, red tiles are stuck, red circles are excitations caused by either. White circles occur as energetic tie-breaks. \label{fig:states}}
\end{figure*}

\label{sec:densities}

\paragraph{Counting on supertiles.}
A substitution tiling is a union of supertiles at every level $k$, each a tile inflated $k$ times. We assign every tile a share of a quantity $Q$ (excitations or clusters). A cluster of $n$ tiles puts $1/n$ on each of its tiles; an excitation, like a vertex, is shared among the tiles around it in proportion to their corner angles. A tile made by several supertiles counts equally towards each of them. Summing gives, for each level-$k$ supertile, a count $Q$ and a number of vertices $V$. A supertile together with every supertile sharing a vertex with it defines its \emph{collared class} $c$, up to rotation and reflection \cite{Baake2013}. The collared substitution matrix records which collared classes a collared supertile's children belong to. Its left Perron--Frobenius eigenvector $\phi_c$ gives the exact frequency of each class in the infinite tiling \cite{Anderson1998}. If every copy of every class holds the same count $Q_c$, then
\begin{equation}
	\rho_Q \;=\; \frac{\sum_c \phi_c\, Q_c}{\sum_c \phi_c\, V_c}
	\label{eq:collared}
\end{equation}
is exact. 

\Cref{fig:states} shows patches of the nine tilings from \Cref{tab:tilings} that exhibit intrinsic excitations in their ground state. Tiles are coloured orange or red representing clusters and stuck tiles, respectively. Red circles indicate excitations arising from clusters and stuck tiles, white circles come from energetic tie-breaks. Clusters of $n$ tiles are highlighted with thicker edges, where a stuck tile is defined as a cluster of size $n=1$. For each tiling, we describe the origin of their excitations in terms of these clusters, and/or their energetic tie-breaks.

\paragraph*{Ammann--Beenker:} \Cref{fig:states}(a), one excitation per stuck tile and two per six-tile cluster, plus a tie-break at every $z=5$ vertex touching no cluster.
\paragraph*{Armchair:} \Cref{fig:states}(b), one excitation per pair of stuck tiles, at a T-junction where it flips two of the three tiles it touches.
\paragraph*{Hat:} \Cref{fig:tokens}(c), one excitation per stuck tile, each an anti-hat.
\paragraph*{H$_{00}$:} \Cref{fig:states}(d) left, no clusters. Each small hexagon has one tie-break, and so does each group of three big hexagons meeting at a vertex. An isolated big hexagon has one tie-break if it has an odd number of $z=5$ corners. Each isolated big hexagon with three $z=5$ corners adds two additional tie-breaks on small hexagons.
\paragraph*{H$_{\frac{1}{2}\frac{1}{2}}$:} \Cref{fig:states}(d), right. One excitation per 9-tile cluster, at its centre, and one per pair of touching 3-tile clusters. An additional three in each group of four 3-tile clusters, where one is pinned outside of the cluster.
\paragraph*{Semi-detached house:} \Cref{fig:states}(e), each excitation pairs a six-tile cluster with a cluster of 1, 4, 13, 40, \dots\ tiles, or, two two-tile clusters.
\paragraph*{Octagonal $m,n = (1, 1)$:} \Cref{fig:states}(f), one excitation where two eight-square clusters touch.
\paragraph*{Penrose P2:} \Cref{fig:states}(g), a fixed whole number of excitations per group of clusters meeting at a vertex, plus tie-breaks at $z=5$ vertices touching no cluster.
\paragraph*{Penrose P3:} \Cref{fig:states}(h), half an excitation per cluster of 1, 2 or 4 tiles; 5/2 per cluster of 5, 7 or 9 tiles.
\paragraph*{Rhombille:} \Cref{fig:states}(i), no clusters; two tie-breaks per isolated small rhomb or group of three, one per group of 3 or 7 large rhombs, and two per group of 9.

\end{document}